\documentclass{WileyMSP-template}
\usepackage{amsmath,amsfonts}
\usepackage{algorithmic}
\usepackage{algorithm}
\usepackage{array}
\usepackage{textcomp}
\usepackage{stfloats}
\usepackage{url}
\usepackage{verbatim}
\usepackage{graphicx}
\usepackage[superscript]{cite}
\usepackage{dcolumn}
\usepackage{bm}
\usepackage[utf8]{inputenc}
\usepackage[T1]{fontenc}
\usepackage{mathptmx}
\usepackage{etoolbox}
\usepackage{subcaption}
\usepackage{makecell}
\usepackage{booktabs}
\usepackage{multirow}
\usepackage{float}
\usepackage{longtable}

\usepackage{xcolor}

\renewenvironment{affiliations}{%
  \par\medskip\large\setlength{\parindent}{0pt}%
}{\par}

\begin{document}

\title{Linking Ionic Redistribution to Efficiency and Short-Circuit Current in Fast and Stabilized Current-Voltage Scans of Perovskite Solar Cells}

\maketitle


\author{Shudi Jiao\textsuperscript{1},}
\author{Zhaosheng Xia\textsuperscript{2},}
\author{Xingang Ren\textsuperscript{2},}
and \author{Wei E.I. Sha\textsuperscript{1,*}}

\begin{affiliations}
\normalsize
\textsuperscript{1}College of Information Science and Electronic Engineering, Zhejiang University, Hangzhou 310058, China\\
\textsuperscript{2}State Key Laboratory of Opto-Electronic Information Acquisition and Protection Technology, Anhui University, Hefei, 230601, China\\
\textsuperscript{*}Corresponding authors: Wei E.I. Sha (weisha@zju.edu.cn).

\end{affiliations}

\justifying

\begin{abstract}

In perovskite solar cells, the difference in power conversion efficiency ($\Delta$PCE) or short-circuit current ($\Delta J_\mathrm{sc}$) between fast and stabilized $J-V$ scans is commonly used to estimate the ionic loss.
However, the relationship between this ionic loss and the corresponding ionic state is not well understood, and the different behavior of $\Delta$PCE and $\Delta J_\mathrm{sc}$ remains unexplained.
In this work, drift-diffusion simulations show that the two differences are read in different ionic states, which are described by the average ionic displacement.
$\Delta$PCE is read close to the ion-free state and contains an ionic gain of the fast scan, whereas $\Delta J_\mathrm{sc}$ contains only the loss at short circuit, where the ions screen the potential drop across the perovskite.
With a fixed device configuration, a higher ion density strengthens the screening and increases $\Delta J_\mathrm{sc}$, whereas $\Delta$PCE increases mainly through the gain of the fast scan.
With a fixed ion density, a larger transport-layer (TL) capacitance leads to a larger potential drop across the perovskite although more ions redistribute, so that both differences almost vanish.
In contrast, a higher interface recombination strongly amplifies $\Delta J_\mathrm{sc}$ although the ionic state is unchanged, and turns the gain in stabilized efficiency relative to the ion-free reference into a loss.
Overall, the ionic loss is determined by the potential drop remaining across the perovskite after screening.
Comparisons across devices or during aging must account for how TL capacitance affects ionic screening and how interface recombination affects the resulting current loss.

\end{abstract}



\section{Introduction}

Mobile ions in metal halide perovskites redistribute under the applied voltage and screen the electric field in the absorber, which reduces charge collection and causes the hysteresis of the $J-V$ curve.\cite{tress2015understanding,richardson2016can,calado2016evidence} 
During operation and aging, the increase of the ion density and the resulting field screening have been identified as a major contribution to the efficiency loss of degrading devices.\cite{thiesbrummel2021universal,thiesbrummel2024ion}
The mobile ion density is quantified by transient ionic current and related electrical techniques.\cite{thiesbrummel2024ion,jiao2026overcoming,schmidt2025many,diethelm2025probing} 
However, during realistic operation or a $J-V$ scan, not all the ions migrate to screen the electric field in the perovskite, so that the ion density is not equivalent to the ionic loss.
Therefore, a comparison of $J-V$ scans is commonly adopted in experiments to estimate the ionic loss.
In scan-rate-dependent $J-V$ measurements, the ions stay in the distribution reached at the preconditioning voltage during the fast scan, whereas they reach steady state at every voltage during the slow scan.
Accordingly, the difference in power conversion efficiency (PCE) or in short-circuit current ($J_\mathrm{sc}$) between the fast scan and the slow scan, $\Delta$PCE or $\Delta J_\mathrm{sc}$, is considered the ionic loss,\cite{le2022quantification,thiesbrummel2021universal} while a change of the fast-scan PCE is assigned to non-ionic losses such as recombination.\cite{thiesbrummel2024ion,torre2025ionic}
To ensure that the ions are fixed in the fast scan, the device is stabilized at a preconditioning voltage and the $J-V$ curve is reconstructed from rapid voltage pulses.\cite{hill2023ionic,hart2024more}

In this way, an ionic loss was found even in devices with little hysteresis at common scan rates,\cite{le2022quantification} and its growth during aging was attributed to an increasing ion density.\cite{thiesbrummel2024ion}
The fast-slow comparison was also applied directly to different device configurations\cite{rombach2025disentangling} and to devices with different transport layers (TLs) or passivation layers on the same perovskite.\cite{scheler2025correlation,he2025point}
This use rests on two assumptions. The fast scan is taken as the reference without ionic effects, and the ionic loss is treated as a property of the ions, so that a different $\Delta$PCE or $\Delta J_\mathrm{sc}$ is attributed to a variation of the mobile ions.
Neither assumption holds in general.
First, the ions accumulate at the interfaces already at the preconditioning voltage, so that $\Delta$PCE contains an ionic gain of the fast scan and overestimates the ionic loss, which can be quantified relative to an equivalent device without mobile ions.\cite{torre2025ionic}
In addition, ions can even raise rather than lower the performance when the effective built-in voltage is low.\cite{torre2025ionic,hart2024more,cowley2026investigation}
Second, $\Delta$PCE was shown to increase with interface recombination at a constant ion density,\cite{torre2025ionic} and the decay of $J_\mathrm{sc}$ after ionic redistribution was reported to be smaller with a self-assembled monolayer than with a polymer as hole-transport layer.\cite{caprioglio2023open} 
Moreover, simulated devices with doped TLs lost almost no efficiency to the ions.\cite{diekmann2021pathways}
Indeed, the ions act on the electronic charge carriers only through the potential they redistribute in the device, and the TL capacitance, set by their dielectric constant, thickness and doping, determines the share of the potential that the ions can take from the perovskite.\cite{courtier2019transport,torre2025visualising,schmidt2025many,jiao2026overcoming}
However, these studies did not relate $\Delta$PCE and $\Delta J_\mathrm{sc}$ to the ionic state in which they are read.
$\Delta J_\mathrm{sc}$ has not been compared with the ion-free reference, and the ionic losses in $J_\mathrm{sc}$ and in the PCE were reported side by side\cite{le2022quantification,thiesbrummel2024ion} without an explanation of their different behavior.
Moreover, the effect of the TL capacitance on $\Delta$PCE and $\Delta J_\mathrm{sc}$ has not been separated from that of the other device properties.
Therefore, when a different TL, a passivated interface or an aged device shows a different $\Delta$PCE or $\Delta J_\mathrm{sc}$, it remains unclear whether the ions or the device has changed.

In this work, using drift-diffusion simulations in which the ionic distribution is frozen at different bias voltages, we show that the stabilized $J-V$ curve is a path through a family of frozen-ion curves, and we use the average ionic displacement to follow the ionic state at a given voltage during the $J-V$ scan.\cite{jiao2026overcoming}
We compare the stabilized scan with the frozen-ion scan, which represents the fast scan with the ions fixed in the preconditioned state, and with the ion-free scan, frozen at the ion-free voltage ($V_\mathrm{if}$) at which the net ionic space charge vanishes.
Along this path, the ions form an ionic dipole that screens the potential drop across the perovskite ($\Delta \phi_\mathrm{PSK}$), which raises the current above $V_\mathrm{if}$ (local gain) and lowers it below (local loss), relative to the ion-free curve.
$\Delta$PCE and $\Delta J_\mathrm{sc}$ read these local effects at two different voltages, i.e., in two different ionic states.
The PCE is read at the maximum power point (MPP), an intermediate state close to the ion-free state at $V_\mathrm{if}$, at which the stabilized device shows an ionic loss or an ionic gain depending on the position of the MPP relative to $V_\mathrm{if}$, and $\Delta$PCE additionally contains the ionic gain of the frozen-ion scan.
In contrast, $\Delta J_\mathrm{sc}$ is read in the final ionic state at short circuit, at which $\Delta \phi_\mathrm{PSK}$ in the ion-free scan is already high enough to collect nearly all photogenerated carriers, contains no ionic gain of the frozen-ion scan and reports the current lost once the ions have screened the potential there. Therefore, the ionic loss in $J_\mathrm{sc}$ does not always follow that in the PCE.
To separate which ionic state a device reaches from how it responds, we vary the ion density ($N_\mathrm{ion}$) and the TL dielectric constant ($\epsilon_\mathrm{TL}$), which change the ionic state, and the interface recombination velocity ($S_\mathrm{int}$), which changes the response.
For a fixed device configuration, a higher ion density screens $\Delta \phi_\mathrm{PSK}$ further and increases the ionic loss in $J_\mathrm{sc}$, whereas the stabilized PCE hardly changes.
With the same ions, a larger TL capacitance leaves a larger $\Delta \phi_\mathrm{PSK}$ although more ions migrate to screen the potential, so that $\Delta J_\mathrm{sc}$ and $\Delta$PCE almost vanish.
In both sweeps, the ionic loss in $J_\mathrm{sc}$ follows the $\Delta \phi_\mathrm{PSK}$ left after the screening, not the displacement of the ions.
However, with the same final ionic state, a higher interface recombination amplifies the ionic loss in $J_\mathrm{sc}$ and turns the ionic gain of the stabilized device into an ionic loss.
Thus, $\Delta$PCE and $\Delta J_\mathrm{sc}$ quantify the response of a device to the ionic redistribution rather than the ions themselves.
Simply comparing $\Delta$PCE or $\Delta J_\mathrm{sc}$ may lead to a misunderstanding of the ionic loss, and the TL capacitance and the interface recombination must be known before ionic losses of different devices or aging stages are compared.
Our findings reveal the physical origin of the two differences and provide a framework to analyze such comparisons.

\section{Results and discussion}

\subsection{Average ionic displacement and ionic loss}

We perform drift-diffusion simulations using a symmetric model (in terms of parameters for electron and hole selectivity and transport to their respective contacts), with an equal density of mobile anions and cations confined to the perovskite layer (complete parameter list in Table\,S1). In the stabilized scan, the device is held at 1.2\,V until steady state and then scanned to 0\,V at 0.01\,V\,s$^{-1}$, slowly enough for the ions to equilibrate at every voltage. 
The fast scan is represented by the frozen-ion scan, in which the device reaches its steady state at a preconditioning voltage ($V_\mathrm{pre}$) and the ionic distribution is then fixed during the $J-V$ sweep.
This mirrors experiments in which the ions are stabilized under bias and the $J-V$ curve is reconstructed from rapid voltage pulses.\cite{hill2023ionic,hart2024more}
The ionic loss is commonly quantified by the difference in PCE or $J_\mathrm{sc}$ between the two scans,\cite{le2022quantification,thiesbrummel2021universal,thiesbrummel2024ion,torre2025ionic}
\begin{equation}
{
\Delta\mathrm{PCE} =\mathrm{PCE}_\mathrm{frozen}-\mathrm{PCE}_\mathrm{stab},
\qquad
\Delta J_\mathrm{sc} =J_\mathrm{sc, frozen}-J_\mathrm{sc, stab}.}
\label{eq: delta pce}
\end{equation}
which takes the fast scan as the reference.

\begin{figure}[t]
\centering
  \includegraphics[width=\linewidth]{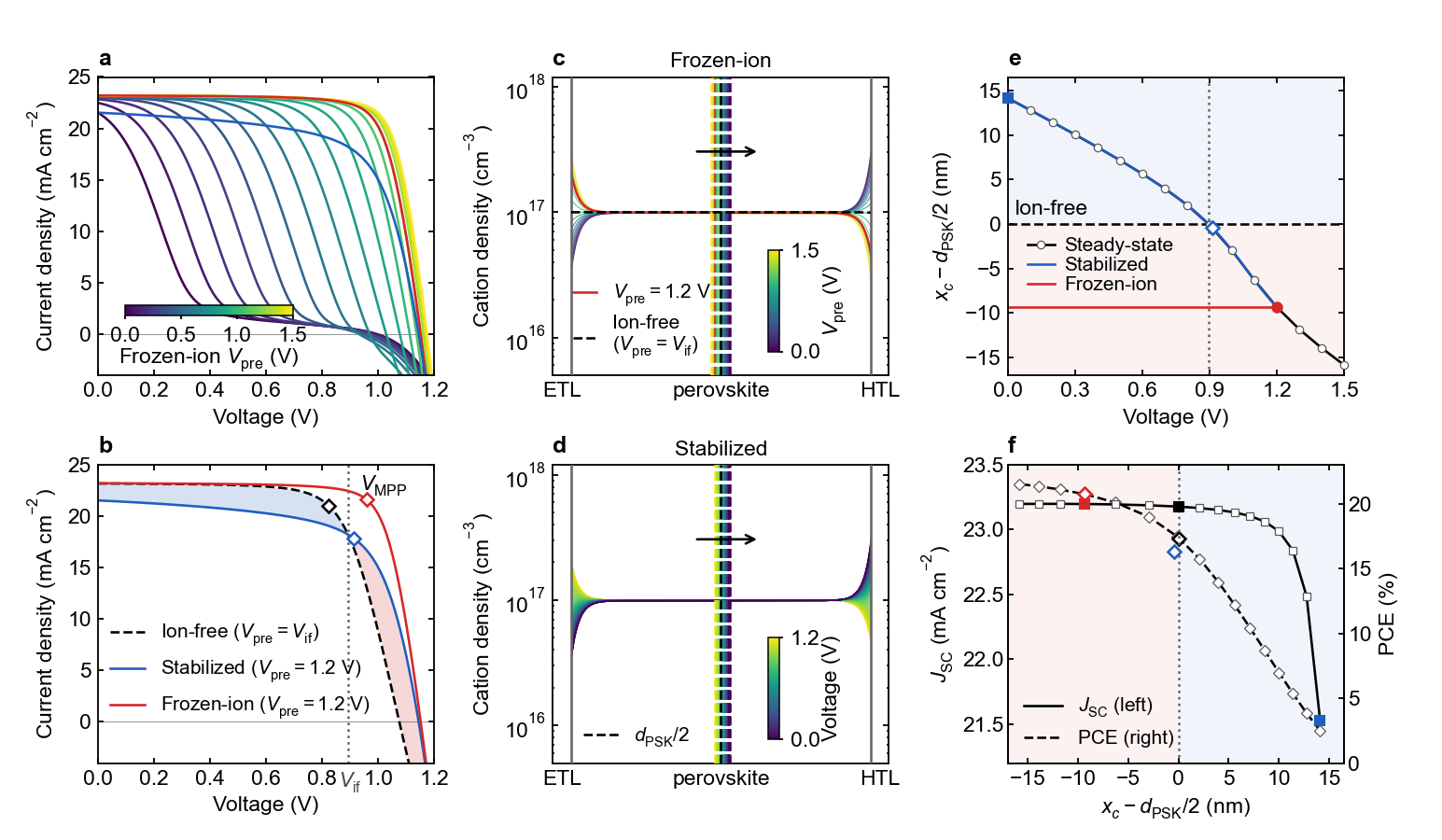}
  \caption{
  (a) Frozen-ion $J-V$ curves for preconditioning voltages $V_\mathrm{pre}$ from 0 to 1.5\,V and the stabilized curve (blue line, 0.01\,V\,s$^{-1}$, preconditioned at $V_\mathrm{bi}$).
  (b) Frozen-ion ($V_\mathrm{pre}=1.2$\,V), ion-free ($V_\mathrm{pre}=V_\mathrm{if}$) and stabilized curves. Diamonds mark the maximum power points (MPPs).
  Cation density profiles 
  (c) frozen at each $V_\mathrm{pre}$ and (d) along the stabilized scan. The colored vertical lines mark the centroids ($\bar{x}_c$), and the arrows point toward decreasing voltage.
  (e) Average cation displacement, $\Delta \bar{x}_c=\bar{x}_c-d_\mathrm{PSK}/2$ along the stabilized scan (blue line) and in the frozen-ion scan with $V_\mathrm{pre}=V_\mathrm{bi}$ (red line). The diamond marks the stabilized MPP, and the dashed line marks the ion-free state.
  (f) $J_\mathrm{sc}$ (squares, left axis) and PCE (diamonds, right axis) of the frozen-ion scans versus $\Delta \bar{x}_c$. The red, black and blue symbols mark the three scans of (b).
  The shaded areas mark the local loss (blue, $V<V_\mathrm{if}$) and the local gain (red, $V>V_\mathrm{if}$) of the stabilized scan.
  The simulation parameters are listed in Table\,S1.}
  \label{fig1}
\end{figure}

Fig.\,\ref{fig1}a shows the frozen-ion $J-V$ curves for $V_\mathrm{pre}$ from 1.5\,V, above the built-in voltage ($V_\mathrm{bi}=1.2$\,V), down to 0\,V, together with the stabilized scan (blue line). 
The frozen-ion curves differ only in the voltage at which the ions were frozen, yet the maximum power point (MPP) shifts with the ionic distribution, reducing the fill factor (FF) and the PCE with decreasing $V_\mathrm{pre}$. 
At low $V_\mathrm{pre}$, the short-circuit current ($J_\mathrm{sc}$) decreases, and the open-circuit voltage ($V_\mathrm{oc}$) also decreases as the frozen ions turn from reinforcing the built-in field to screening it, then passes through a minimum and rises slightly, where the curves become S-shaped.
There, the ions are frozen in a distribution that screens the field at $V_\mathrm{pre}$, so that at higher voltages the field in the perovskite is inverted and drives the photogenerated carriers away from their selective contacts, making the current collapse to a small tail far below $V_\mathrm{oc}$ and the curve crosses zero only at a higher voltage. The strong decrease of the PCE and the S-shaped curves induced by the frozen ionic distribution have also been observed in experiments.\cite{hill2023ionic}
Because electrons and holes respond much faster than the ions, the current at any instant is determined by the applied voltage and the momentary ionic distribution, which together set the potential distribution acroess the perovskite and TLs.
In the stabilized scan, the ions are in steady state at every voltage, so that their distribution at a voltage is the one frozen at $V_\mathrm{pre}=V$. 
The stabilized curve is therefore a path across the frozen-ion family that meets each curve at $V=V_\mathrm{pre}$, i.e., it starts on the curve of $V_\mathrm{pre}=1.2$\,V and ends at the $J_\mathrm{sc}$ of the curve of $V_\mathrm{pre}=0$\,V (blue line in Fig.\,\ref{fig1}a).

Fig.\,\ref{fig1}c and d show the ionic distributions frozen at each $V_\mathrm{pre}$ and along the stabilized scan, respectively. The anion profile mirrors the cation profile relative to the midplane of the perovskite; for simplicity, we only show cation distribution in this work. 
At the ion-free voltage ($V_\mathrm{if}$), the perovskite is field-free in steady state, so the ions remain uniformly distributed and the net ionic space charge vanishes (the black dashed line in Fig.\,\ref{fig1}c).\cite{torre2025ionic}
The curve frozen at $V_\mathrm{if}$ thus shows the device without ionic effects.
With $V_\mathrm{pre}>V_\mathrm{if}$, cations and anions accumulate at the ETL side and HTL side, respectively, inducing an electric field that adds to the built-in field and assists charge extraction. For $V_\mathrm{pre}<V_\mathrm{if}$, the polarity the ionic field is reversed and potential share across the perovskite of the built-in field is screened.
Thus, relative to the ion-free curve, the curves with $V_\mathrm{pre} > V_\mathrm{if}$ deliver a higher current at a given voltage (local gain), and a lower current (local loss) with $V_\mathrm{pre} < V_\mathrm{if}$.
Torre Cachafeiro and Tress defined the ionic gain and loss for the PCE, relative to the ion-free device;\cite{torre2025ionic} here, we compare the currents at the same voltage and therefore speak of a local gain and loss. Ionic gain or loss is still used to compare PCE and $J_\mathrm{sc}$.
Three cases that matter for Eq.\,\eqref{eq: delta pce} are compared in Fig.\,\ref{fig1}b: the frozen-ion scan ($V_\mathrm{pre}=V_\mathrm{bi}=1.2$\,V, red), the ion-free scan ($V_\mathrm{pre}=V_\mathrm{if}$, black dashed), and the stabilized scan (blue).
The frozen-ion scan shows a local gain along the whole curve, so that the PCE (diamonds in Fig.\,\ref{fig1}b and f) of the fast scan carries an ionic gain.
As shown in Fig.\,\ref{fig1}d, the stabilized scan starts from the same ionic distribution and shares this local gain above $V_\mathrm{if}$. As the voltage decreases, the ions follow, and the curve crosses the ion-free curve at $V_\mathrm{if}$ and shows a current loss below it (red and blue areas in Fig.\,\ref{fig1}b).
We split $\Delta$PCE of Eq.\,\eqref{eq: delta pce} into the ionic gain of the frozen-ion scan, $\mathrm{PCE}_\mathrm{frozen}-\mathrm{PCE}_\mathrm{if}$, and the ionic loss of the stabilized device, $\mathrm{PCE}_\mathrm{if}-\mathrm{PCE}_\mathrm{stab}$ (an ionic gain if negative).\cite{torre2025ionic}
The stabilized MPP lies just above $V_\mathrm{if}$ in the gain region, whereas the ion-free MPP lies in the loss region, where the ion-free curve delivers a much higher current, so that the stabilized device delivers its power at a higher voltage but at a lower current, and here the lower current outweighs the higher voltage, resulting in an ionic loss. 
Because the two curves cross at $V_\mathrm{if}$, the stabilized device necessarily shows an ionic loss if its MPP lies below $V_\mathrm{if}$, and an ionic gain if the ion-free MPP lies above $V_\mathrm{if}$; in between, as here, the balance of the higher voltage and the lower current decides.

\color{black}
Thus, these ionic effects originate from the ionic distribution, which is the only difference between the curves in Fig.\,\ref{fig1}a and b.
To quantitatively describe the ionic distribution, we calculate the average ionic displacement from the ionic profiles in Fig.\,\ref{fig1}c and d, given by the shift of the density-weighted
centroid ($\bar{x}_i$) of each distribution (colored vertical lines in Fig.\,\ref{fig1}c and d).\cite{jiao2026overcoming}
As the ions redistribute to screen the field,
\begin{equation}
\begin{split}
    \bar{x}_i
    = 
       \frac{\int_0^{d_{\mathrm{PSK}}} x\, n_i(x)\,dx}
            {\int_0^{d_{\mathrm{PSK}}} n_i(x)\,dx}
    =
      \frac{\int_0^{d_{\mathrm{PSK}}} x\, n_i(x)\,dx}
            {N_\mathrm{ion}\,d_\mathrm{PSK}},
\end{split}
\label{eq: CoM}
\end{equation}
where, $n_i(x)$ is the distribution of ionic species $i$ ($i = c,\,a$ for cations and anions) with conserved density $N_\mathrm{ion}$, and $x$ is the position in the perovskite layer between the ETL interface ($x=0$) and the HTL interface ($x=d_\mathrm{PSK}$). 
Fig.\,\ref{fig1}e shows the average ionic displacement, $\Delta \bar{x}_i=\bar{x}_i - d_\mathrm{PSK}/2$, separating the centroids of cations and anions by $2\Delta \bar{x}_c$ due to $\Delta \bar{x}_a=-\Delta \bar{x}_c$.
This separation of positive and negative ionic charge forms an ionic dipole, which vanishes in the ion-free state, reinforces the built-in field for $\Delta \bar{x}_c<0$ and screens it for $\Delta \bar{x}_c>0$.
The circles show the steady-state values at each $V_\mathrm{pre}$.
With decreasing voltage, the cation centroid moves from the ETL side to the HTL side (arrows in Fig.\,\ref{fig1}c and d): $\Delta \bar{x}_c$ increases monotonically and crosses zero at $V_\mathrm{if}$. Along the stabilized scan (blue line), $\Delta \bar{x}_c$ coincides with the frozen-ion values, which confirms that the ions reach the steady state at every voltage, whereas the frozen-ion scan keeps its initial $\Delta \bar{x}_c$ (red line).
At intermediate scan rates, the ions lag behind the voltage, and the curves lie between these two limits (Fig.\,S\ref{fig: SI_figure_scan rate and ion density}).
The stabilized MPP (blue diamonds in Fig.\,\ref{fig1}b,\,e and\,f) is an intermediate state of the ion migration, close to the ion-free state, whereas at short circuit do the ions reach the final state with the largest accumulation at the TL interfaces.
As shown in Fig.\,\ref{fig1}f, the PCE decreases continuously with increasing $\Delta \bar{x}_c$, however $J_\mathrm{sc}$ keeps a constant in the local gain region ($\Delta \bar{x}_c<0$) and decreases only once the ions have screened most of the potential drop across the perovskite ($\Delta \phi_\mathrm{PSK}$). 
As shown in Fig.\,S\ref{fig: SI_phi_PSK_frozen ion}, the field at short circuit of the ion-free state already collects nearly all carriers at short circuit, thus the ions barely affect the charge extraction and no ionic gain is shown in the frozen-ion scan. 

The magnitude of $\Delta J_\mathrm{sc}$ follows from how much potential the final ionic state leaves across the perovskite and from how strongly charge collection depends on it; both depend on the device and not on the ions alone. In the following, we therefore treat two questions separately: which ionic state a device reaches, i.e., how far the ions move and where $V_\mathrm{if}$ lies, and how the device responds to a given ionic state.

\subsection{Ion density dependence of $\Delta$PCE and $\Delta J_\mathrm{sc}$}

\begin{figure}[t]
\centering
  \includegraphics[width=\linewidth]{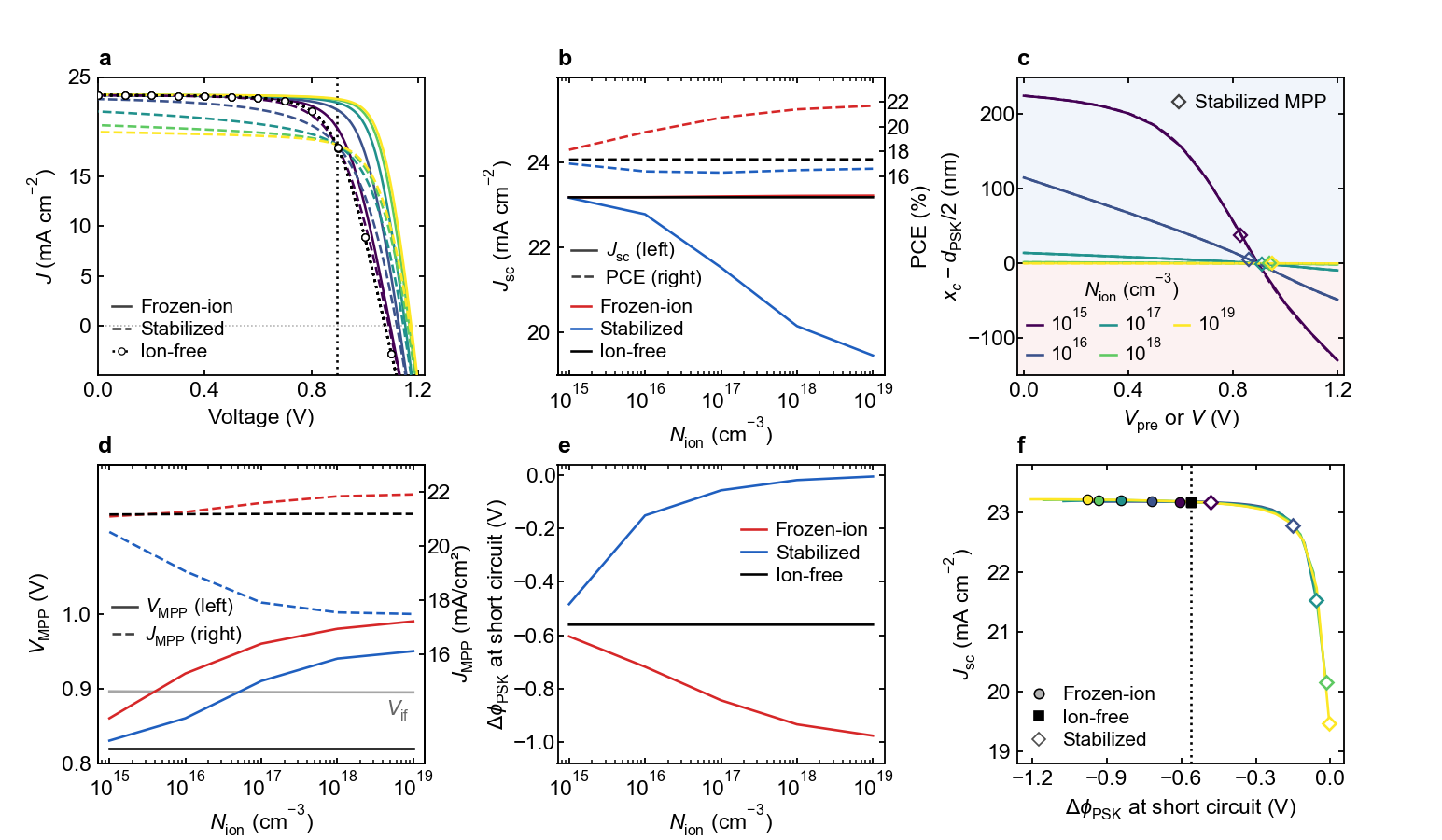}
    \caption{
    (a) Frozen-ion ($V_\mathrm{pre}=V_\mathrm{bi}$, solid), stabilized (0.01\,V\,s$^{-1}$, dashed) and ion-free ($V_\mathrm{pre}=V_\mathrm{if}$, dotted with circles) $J$-$V$ curves. The vertical dotted line marks $V_\mathrm{if}$. 
    (b) $J_\mathrm{sc}$ (solid, left axis) and PCE (dashed, right axis) of the three scans versus $N_\mathrm{ion}$. 
    (c) Average cation displacement, $\Delta\bar{x}_c=\bar{x}_c-d_\mathrm{PSK}/2$ along the stabilized scans versus voltage. Diamonds mark the stabilized MPP, and the shaded areas mark the local loss and the local gain.
    (d) $V_\mathrm{MPP}$ (solid, left axis) and $J_\mathrm{MPP}$ (dashed, right axis) at the MPP of the three scans, and $V_\mathrm{if}$ (grey line), versus $N_\mathrm{ion}$. 
    (e) Potential drop across the perovskite at short circuit, $\Delta\phi_\mathrm{PSK}$, of the three scans versus $N_\mathrm{ion}$. 
    (f) $J_\mathrm{sc}$ of the frozen-ion states versus $\Delta\phi_\mathrm{PSK}$ at short circuit for each ion density, with the frozen-ion (circles), ion-free (square) and stabilized (diamonds) states marked. The dotted line marks $\Delta\phi_\mathrm{PSK}$ of the ion-free state.}
  \label{fig2_ion density sweep}
\end{figure}

Because the mobile ion density increases during operation and aging,\cite{thiesbrummel2021universal,thiesbrummel2024ion} we first vary the ion density ($N_\mathrm{ion}$) from $10^{15}$ to $10^{19}$\,cm$^{-3}$ and keep all other parameters unchanged.
Fig.\,\ref{fig2_ion density sweep}a shows the three curves of Fig.\,\ref{fig1}b for each ion density. $V_\mathrm{if}$ and the ion-free curve are the same for all ion densities, so that the ion-free $J_\mathrm{sc}$ and PCE are a fixed reference. In the frozen-ion scan, $V_\mathrm{oc}$ increases with $N_\mathrm{ion}$, whereas $J_\mathrm{sc}$ stays at the ion-free value. 
All stabilized curves cross the ion-free curve at $V_\mathrm{if}$, and both the local gain above and the local loss below grow with $N_\mathrm{ion}$.
Fig.\,\ref{fig2_ion density sweep}b compares $J_\mathrm{sc}$ and PCE. 
The frozen-ion $J_\mathrm{sc}$ coincides with the ion-free one at every density, whereas the stabilized $J_\mathrm{sc}$ decreases monotonically, so that $\Delta J_\mathrm{sc}$ significantly rises from almost zero.
In contrast, the stabilized PCE decreases slightly up to $10^{17}$\,cm$^{-3}$ and recovers slightly above it.
Nevertheless, $\Delta$PCE in Eq.\,\eqref{eq: delta pce} increases, which is mainly because the frozen-ion PCE increases (red dashed line in Fig.\,\ref{fig2_ion density sweep}b).

The different trends of the frozen-ion and the stabilized PCE in Fig.\,\ref{fig2_ion density sweep}b follow the change of ions on $\Delta \phi_\mathrm{PSK}$ at MPP in the two scans.
The MPP lies close to $V_\mathrm{if}$, where $\Delta \phi_\mathrm{PSK}$ without ions is much smaller than at short circuit (black lines in Fig.\,S\ref{fig: SI_ion density sweep_phi PSK at MPP} and Fig.\,\ref{fig2_ion density sweep}e).
The frozen-ion scan keeps the state at $V_\mathrm{pre}=V_\mathrm{bi}$, a reinforcing ionic distribution ($\Delta \bar{x}_c < 0$) at every ion density (Fig.\,\ref{fig2_ion density sweep}c).
This distribution reinforces $\Delta \phi_\mathrm{PSK}$ more strongly at a higher $N_\mathrm{ion}$, and the frozen ions keep this reinforcement at every voltage.
Therefore, the field drives extraction up to a higher voltage than in the ion-free scan, so that $V_\mathrm{oc}$ and the voltage at the MPP ($V_\mathrm{MPP}$) increase with $N_\mathrm{ion}$ (Fig.\,\ref{fig2_ion density sweep}a and d). 
Nevertheless, $\Delta \phi_\mathrm{PSK}$ at the frozen-ion MPP still increases with $N_\mathrm{ion}$ and exceeds that of the ion-free scan (Fig.\,S\ref{fig: SI_ion density sweep_phi PSK at MPP}), so that the current at the MPP ($J_\mathrm{MPP}$) increases slightly as well. Therefore, the frozen-ion PCE increases in Fig.\,\ref{fig2_ion density sweep}b, and with it the ionic gain.
In the stabilized scan, the ions follow the voltage, and $\Delta \bar{x}_c$ crosses zero at $V_\mathrm{if}$ at every ion density (Fig.\,\ref{fig2_ion density sweep}c).
The ions screen $\Delta \phi_\mathrm{PSK}$, which drives extraction below $V_\mathrm{if}$ and opposes it above. As a result, the growth of the local gain and loss region with increasing ion density, shifting the MPP to a higher voltage and a lower current (Fig.\,\ref{fig2_ion density sweep}d).
With $N_\mathrm{ion}<10^{17}$\,cm$^{-3}$, the MPP lies below $V_\mathrm{if}$, where the ions form a screening distribution (diamonds in Fig.\,\ref{fig2_ion density sweep}c) and remove a growing part of $\Delta \phi_\mathrm{PSK}$, so that $J_\mathrm{MPP}$ falls more strongly than $V_\mathrm{MPP}$ rises, and the PCE decreases.
From $10^{17}$\,cm$^{-3}$ on, the MPP lies in the gain region, but $\Delta \phi_\mathrm{PSK}$ is almost zero (Fig.\,S\ref{fig: SI_ion density sweep_phi PSK at MPP}),
so that $J_\mathrm{MPP}$ stays close to the fixed current at $V_\mathrm{if}$ while $V_\mathrm{MPP}$ still rises, and the PCE recovers slightly.

$J_\mathrm{sc}$ in Fig.\,\ref{fig2_ion density sweep}b seems to contradict the average ionic displacement in Fig.\,\ref{fig2_ion density sweep}c. The ionic loss in $J_\mathrm{sc}$ grows with $N_\mathrm{ion}$ although the ions move less. 
The displacement at short circuit shrinks from almost $d_\mathrm{PSK}/2$ at $N_\mathrm{ion}=10^{15}\,\mathrm{cm}^{-3}$, where the cations are depleted from almost the entire perovskite, to almost zero at $N_\mathrm{ion}=10^{19}\,\mathrm{cm}^{-3}$, where the space charge is confined to thin layers at the interfaces (Fig.\,S\ref{fig: SI_ion density sweep_ion distribution}).
Thus, $\Delta\bar{x}_c$ reflects the fraction of the ions that is displaced, not the amount of displaced ionic charge. Only at a fixed ion density does a larger displacement correspond to a larger ionic loss, as in Fig.\,\ref{fig1}f.
However, when ion density increases, both the reinforcement of $\Delta \phi_\mathrm{PSK}$ in the frozen-ion scan and the screening in the stabilized scan increase relative to the ion-free state (Fig.\,\ref{fig2_ion density sweep}e).
The potential to be screened is the same at every ion density (black line in Fig.\,\ref{fig2_ion density sweep}e and f), and the shift of the potential by the ions scales with the displaced ionic charge, $2qN_\mathrm{ion}\Delta\bar{x}_c$ per unit area, which is determined by both density and displacement. 
At $10^{15}$\,cm$^{-3}$, the field is barely screened although almost all ions are displaced, whereas at high ion densities, a small fraction of the ions screens it almost completely, so that the displacement decreases with increasing $N_\mathrm{ion}$.
Plotted versus $\Delta \phi_\mathrm{PSK}$ at short circuit (Fig.\,\ref{fig2_ion density sweep}f), $J_\mathrm{sc}$ of the frozen-ion states of all densities falls on one curve. For a fixed device structure, $J_\mathrm{sc}$ is determined by the potential drop that the ions leave across the perovskite. The ion-free $\Delta \phi_\mathrm{PSK}$ is already high enough to saturate $J_\mathrm{sc}$, so that the frozen-ion scan yields no additional current, whereas the stabilized $J_\mathrm{sc}$ decreases only once the ions have screened most of $\Delta \phi_\mathrm{PSK}$.

Thus, $\Delta\bar{x}_c$ shows how far the ions have to move to screen the field, rather than how strongly they act. 
The ion density changes both the displacement and the potential drop across the perovskite, but $\Delta J_\mathrm{sc}$ and $\Delta$PCE respond differently because they are read at different voltages, i.e., in different ionic states. 
$\Delta J_\mathrm{sc}$ is read in the final state at short circuit, where the ion-free device has more potential than charge collection requires. Therefore, it contains only the ionic loss and grows as the screening completes. $\Delta$PCE is read at the MPPs, close to $V_\mathrm{if}$, where $\Delta \phi_\mathrm{PSK}$ is small. There, the ions of the stabilized scan complete the screening already at a moderate ion density, whereas the frozen ions add a reinforcement that grows with $N_\mathrm{ion}$, so that the ionic loss of the stabilized device is limited and the ionic gain of the frozen-ion scan dominates.

\subsection{Suppression of ionic loss at high transport-layer capacitance}

\begin{figure}[t]
\centering
  \includegraphics[width=0.75\linewidth]{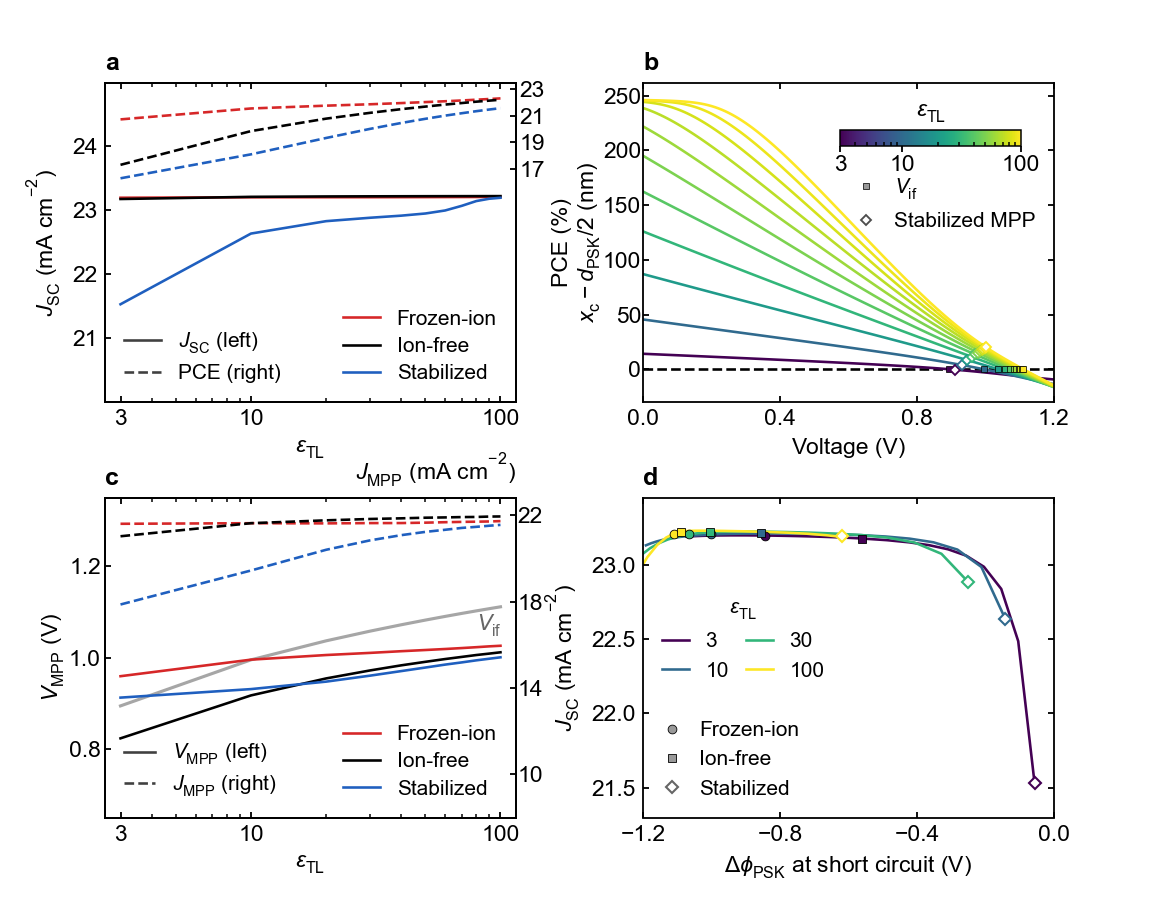}
  \caption{(a) $J_\mathrm{sc}$ (solid, left axis) and PCE (dashed, right axis) of the frozen-ion ($V_\mathrm{pre}=V_\mathrm{bi}$), ion-free ($V_\mathrm{pre}=V_\mathrm{if}$) and stabilized (0.01\,V\,s$^{-1}$) scans versus $\epsilon_\mathrm{TL}$. (b) Average cation displacement, $\Delta\bar{x}_c=\bar{x}_c-d_\mathrm{PSK}/2$, along the stabilized scans. Squares mark $V_\mathrm{if}$, and diamonds mark the stabilized MPP. (c) $V_\mathrm{MPP}$ (solid, left axis) and $J_\mathrm{MPP}$ (dashed, right axis) at the MPP of the three scans, and $V_\mathrm{if}$ (grey line), versus $\epsilon_\mathrm{TL}$. (d) $J_\mathrm{sc}$ of the frozen-ion states versus $\Delta\phi_\mathrm{PSK}$ at short circuit for $\epsilon_\mathrm{TL}=3$, 10, 30 and 100, with the frozen-ion (circles), ion-free (squares) and stabilized (diamonds) states marked.}
  \label{fig3_dielectric constant sweep}
\end{figure}

In the previous subsection, we showed that the ionic loss is determined by the potential drop across the perovskite that is screened by ions, whereas $\Delta \phi_\mathrm{PSK}$ without ions is set by the layer stack.
In addition, a different TL was reported to reduce the loss caused by the ions.\cite{caprioglio2023open,diekmann2021pathways}
Therefore, we keep the ion density here and vary the potential instead.
The dielectric constant of the TLs ($\epsilon_\mathrm{TL}$) sets the TL capacitance ($C_\mathrm{TL}=\epsilon_0 \epsilon_\mathrm{TL}/d_\mathrm{TL}$, where the TL thickness is $d_\mathrm{TL}$) and thereby the share of $V_\mathrm{bi}$ that drops across them at short circuit.\cite{courtier2019transport,torre2025visualising,schmidt2025many}
We vary $\epsilon_\mathrm{TL}$ of both TLs from 3 to 100 and keep all other parameters unchanged, as when the ionic loss of devices with different TLs is compared. The frozen-ion and stabilized scans are preconditioned at $V_\mathrm{bi}$.

Fig.\,\ref{fig3_dielectric constant sweep}a compares $J_\mathrm{sc}$ and PCE of the three scans. With increasing $\epsilon_\mathrm{TL}$, the difference between the frozen-ion and the stabilized scan almost vanishes in both $J_\mathrm{sc}$ and PCE.
The PCE increases in all three scans, and the stabilized PCE lies below the ion-free PCE at every $\epsilon_\mathrm{TL}$ and approaches it at a high $\epsilon_\mathrm{TL}$.
Whereas only the stabilized $J_\mathrm{sc}$ increases, while the frozen-ion and ion-free $J_\mathrm{sc}$ are constant. 
Unlike in the ion density sweep, the ion-free scan is not a fixed reference here, because the TLs change the ion-free curve itself, which is not an ionic effect. As shown in Fig.\,S\ref{fig: SI_TL dielectric constant sweep_jv}, $V_\mathrm{oc}$, FF, and PCE of the ion-free scan increase with increasing $\epsilon_\mathrm{TL}$, whereas $J_\mathrm{sc}$ is almost unchanged.
Therefore, the ion-free PCE approaches the frozen-ion PCE, and the ionic gain of the frozen-ion PCE over the ion-free PCE decreases to almost zero.
Thus, the decrease of $\Delta$PCE results mainly from the vanishing ionic gain of the frozen-ion scan. 

Fig.\,\ref{fig3_dielectric constant sweep}b shows the average ionic displacement along the stabilized scans, computed by Eq.\,\eqref{eq: CoM} from the ionic distributions in Fig.\,S\ref{fig: SI TL dielectric constant sweep_ion distribution.png}. The displacement is similar at $V_\mathrm{pre}$ but differs strongly at short circuit.
A larger $C_\mathrm{TL}$ reduces the potential share of the TLs (Fig.\,S\ref{fig: SI_TL dielectric constant sweep_phi PSK}), so that $V_\mathrm{if}$ increases, as shown by the zero crossing of $\Delta \bar{x}_c$ along the stabilized scans in Fig.\,\ref{fig3_dielectric constant sweep}b (squares) and by the grey line in Fig.\,\ref{fig3_dielectric constant sweep}c.
As $V_\mathrm{if}$ approaches $V_\mathrm{pre}$, the ions preconditioned at $V_\mathrm{bi}$ reinforce the field less, so that the local gain of the frozen-ion over the ion-free curve shrinks (Fig.\,S\ref{fig: SI_TL dielectric constant sweep_jv}).
At the MPP, $\Delta \phi_\mathrm{PSK}$ of the frozen-ion scan hardly changes, whereas that of the ion-free scan increases towards it (Fig.\,S\ref{fig: SI_TL dielectric constant sweep_phi PSK}).
Therefore, the frozen-ion $V_\mathrm{MPP}$, $J_\mathrm{MPP}$ (Fig.\,\ref{fig3_dielectric constant sweep}c) and PCE (Fig.\,\ref{fig3_dielectric constant sweep}a) increase only slightly, and the ion-free scan approaches them.
In the stabilized scan, the MPP lies above $V_\mathrm{if}$ only at $\epsilon_\mathrm{TL}=3$, where the ions screen $\Delta \phi_\mathrm{PSK}$ at the MPP completely (Fig.\,S\ref{fig: SI_TL dielectric constant sweep_phi PSK}) and the MPP lies at a much higher voltage but a lower current than the ion-free MPP, as discussed above. 
From $\epsilon_\mathrm{TL}=10$ on, it lies below $V_\mathrm{if}$, in the loss region (Fig.\,\ref{fig3_dielectric constant sweep}c), where the ions form a screening distribution (diamonds in Fig.\,\ref{fig3_dielectric constant sweep}b). 
However, the higher $\epsilon_\mathrm{TL}$ is, the more of $\Delta \phi_\mathrm{PSK}$ the ions leave at the MPP although they are displaced farther, because both the potential to be screened and the ionic charge that its screening takes increase with $C_\mathrm{TL}$. Therefore, $J_\mathrm{MPP}$, $V_\mathrm{MPP}$, and the PCE of the stabilized scan approach those of the ion-free scan.

The stabilized $J_\mathrm{sc}$ again seems to contradict the displacement in Fig.\,\ref{fig3_dielectric constant sweep}b, here in the opposite direction. The ionic loss in $J_\mathrm{sc}$ vanishes although the ions move farther and displace more ionic charge at a higher $\epsilon_\mathrm{TL}$.
To screen $\Delta \phi_\mathrm{PSK}$ at short circuit, the ions have to move the built-in potential into the TLs, which takes an ionic charge of about $C_\mathrm{TL}V_\mathrm{bi}/2$ at each TL interface,\cite{jiao2026overcoming,thiesbrummel2024ion,schmidt2025many} whereas the ions can provide at most $qN_\mathrm{ion}d_\mathrm{PSK}$.
In Fig.\,\ref{fig2_ion density sweep}, $C_\mathrm{TL}$ was fixed, and a higher ion density provided this charge with a smaller fraction of the ions, i.e., with a smaller displacement.
Here, $N_\mathrm{ion}$ is fixed and the required charge increases with $\epsilon_\mathrm{TL}$, so that the displacement grows. 
The potential to be screened increases with $\epsilon_\mathrm{TL}$ as well (Fig.\,S\ref{fig: SI_TL dielectric constant sweep_phi PSK}). 
At a high $\epsilon_\mathrm{TL}$, the available ionic charge is exhausted before the field in the bulk is removed.
Therefore, the redistributed ions leave a larger $\Delta \phi_\mathrm{PSK}$ across the perovskite (diamonds in Fig.\,\ref{fig3_dielectric constant sweep}d), and the stabilized $J_\mathrm{sc}$ increases in Fig.\,\ref{fig3_dielectric constant sweep}a.
As in the $N_\mathrm{ion}$ sweep, $\Delta \phi_\mathrm{PSK}$ is high enough in the frozen-ion and ion-free scans, so that their $J_\mathrm{sc}$ coincide at every $\epsilon_\mathrm{TL}$ (circles and squares in Fig.\,\ref{fig3_dielectric constant sweep}d).

Thus, at a fixed ion density, a larger $C_\mathrm{TL}$ makes the ions move farther but act less, because it increases both the potential drop across the perovskite without ions and the ionic charge that the TLs require. Therefore, at a high $\epsilon_\mathrm{TL}$, the ions leave enough $\Delta \phi_\mathrm{PSK}$ for charge collection at short circuit and change it only slightly at the MPP, so that $\Delta J_\mathrm{sc}$ and $\Delta$PCE almost vanish.
This result is consistent with the smaller decay of $J_\mathrm{sc}$ reported for a self-assembled monolayer as hole-transport layer,\cite{caprioglio2023open} which has a much larger capacitance than a polymer layer.
Together with the ion density sweep, this answers the first question. The ionic state that a device reaches follows from the charge that the TLs require and the charge that the ions can provide, and the ionic loss in $J_\mathrm{sc}$ follows the potential drop that this state leaves across the perovskite. 

\subsection{Amplification of ionic loss by interfacial recombination}

\begin{figure}[t]
\centering
  \includegraphics[width=0.75\linewidth]{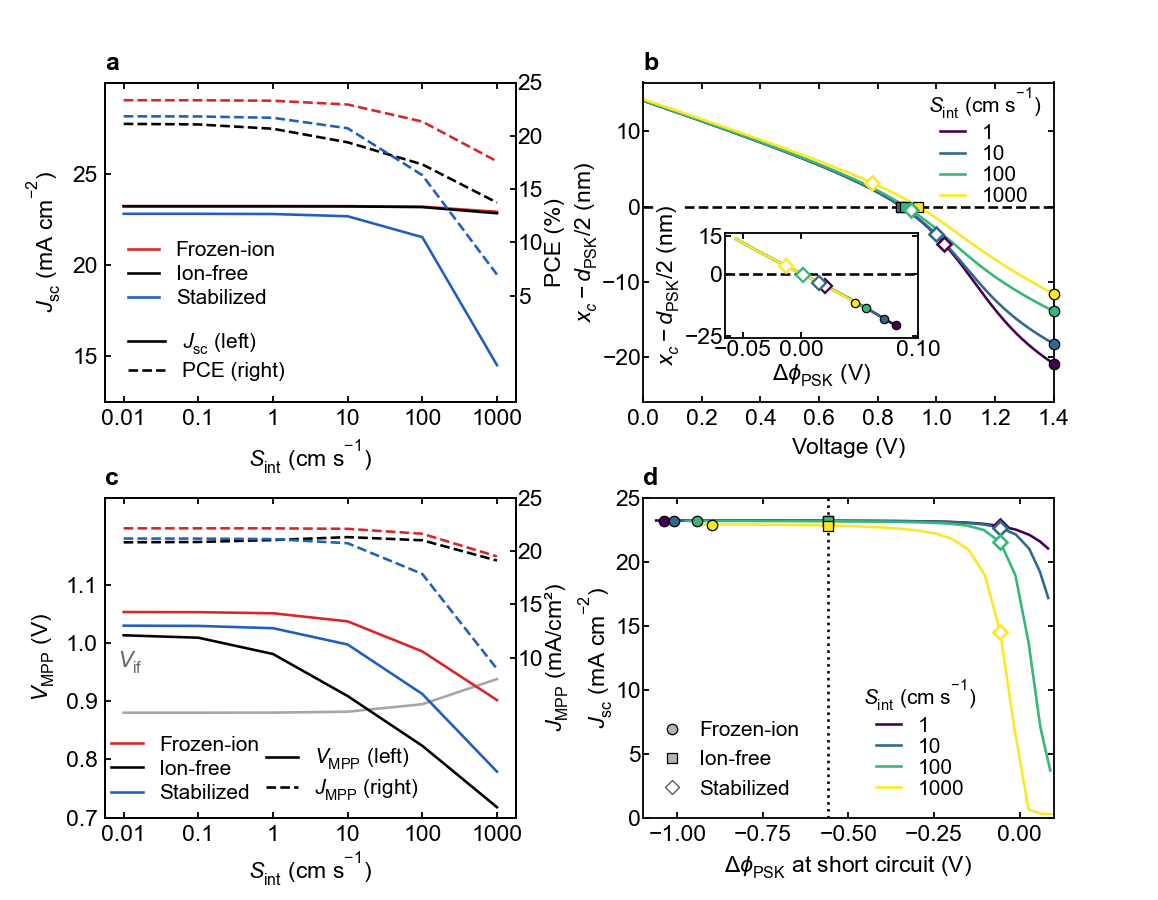}
  \caption{
  (a) $J_\mathrm{sc}$ (solid, left axis) and PCE (dashed, right axis) of the frozen-ion ($V_\mathrm{pre}=1.4$\,V), ion-free ($V_\mathrm{pre}=V_\mathrm{if}$) and stabilized (0.01\,V\,s$^{-1}$) scans versus $S_\mathrm{int}$. 
  (b) Average cation displacement, $\Delta\bar{x}_c=\bar{x}_c-d_\mathrm{PSK}/2$, along the stabilized scans. Circles mark the preconditioned states, squares mark $V_\mathrm{if}$, and diamonds mark the stabilized MPP. Inset: average cation displacement versus the potential drop across the perovskite, $\Delta\phi_\mathrm{PSK}$. 
  (c) $V_\mathrm{MPP}$ (solid, left axis) and $J_\mathrm{MPP}$ (dashed, right axis) at the MPP of the three scans, and $V_\mathrm{if}$ (grey line), versus $S_\mathrm{int}$. 
  (d) $J_\mathrm{sc}$ of the frozen-ion states versus $\Delta\phi_\mathrm{PSK}$ at short circuit for $S_\mathrm{int}=$1\,10\,100\,1000\,cm\,s$^{-1}$, with the frozen-ion (circles), ion-free (squares) and stabilized (diamonds) states marked.}
  \label{fig4_Sint sweep}
\end{figure}

The interplay of mobile ions and recombination shapes the hysteresis of PSCs and can lead to unusual $J-V$ curves, such as S-shaped curves and inverted hysteresis.\cite{calado2016evidence,wang2024device,jacobs2017hysteresis}
Besides the ion density, interface recombination is considered another important parameter that affects the device performance during aging, and it has been reported to strongly affect the ionic loss.\cite{peng2025locating,liang2025deactivation}
Here, we turn to the second question, how the device responds to a given ionic state.
Therefore, we vary an electronic parameter, the interface recombination velocity ($S_\mathrm{int}$) at both perovskite/TL interfaces, from 0.01 to 1000\,cm\,s$^{-1}$ and keep all other parameters unchanged.
All the scans are preconditioned at 1.4\,V, above the $V_\mathrm{oc}$ of every device in this subsection.

Fig.\,\ref{fig4_Sint sweep}a compares $J_\mathrm{sc}$ and PCE of the three scans. As above, the frozen-ion $J_\mathrm{sc}$ coincides with that of the ion-free scan and is barely changed, whereas the stabilized $J_\mathrm{sc}$ decreases strongly above 10\,cm\,s$^{-1}$.
The PCE decreases in all three scans. Unlike above, the stabilized PCE lies above the ion-free PCE at low $S_\mathrm{int}$, whereas at high $S_\mathrm{int}$ it falls below the ion-free PCE, i.e., the ionic gain turns into an ionic loss, which is consistent with previous reports.\cite{torre2025ionic,hart2024more,cowley2026investigation}
In contrast, $\Delta J_\mathrm{sc}$ and $\Delta$PCE from Eq.\,\eqref{eq: delta pce} grow monotonically with $S_\mathrm{int}$, which is commonly read as an increasing ionic loss.\cite{le2022quantification,thiesbrummel2024ion}
However, as shown in Fig.\,\ref{fig4_Sint sweep}b and S\ref{fig: SI_int R sweep_phi PSK}, interface recombination does not change the potential distribution in the layer stack at short circuit, which leads to the same ionic displacement there, i.e., to the same ionic state, whereas $V_\mathrm{if}$ (squares) and $\Delta \bar{x}_c$ at $V_\mathrm{pre}$ (circles) vary with $S_\mathrm{int}$.
In steady state, the ions are in equilibrium with the electrostatic potential in the perovskite, so that their displacement is a unique function of $\Delta\phi_\mathrm{PSK}$. Plotted against it, the states of all devices fall on one line (inset of Fig.\,\ref{fig4_Sint sweep}b).
At $V_\mathrm{pre}$, a higher $S_\mathrm{int}$ causes a lower $V_\mathrm{oc}$, so that less potential is left across the perovskite and the reinforcing dipole shrinks (circles).
$V_\mathrm{if}$, the voltage at which $\Delta \phi_\mathrm{PSK}$ and $\Delta \bar{x}_c$ are zero, increases slightly with $S_\mathrm{int}$ as well.

As shown in Fig.\,\ref{fig4_Sint sweep}c, a higher $S_\mathrm{int}$ lowers $V_\mathrm{MPP}$ in all scans, so that the MPPs move from the gain region into the loss region.
Thus, the PCE is read at a different voltage relative to $V_\mathrm{if}$.
At low $S_\mathrm{int}$, the MPPs lie above $V_\mathrm{if}$, where the ions form a reinforcing distribution at the stabilized MPP (diamonds in Fig.\,\ref{fig4_Sint sweep}b) and remove a $\Delta\phi_\mathrm{PSK}$ that opposes extraction (Fig.\,S\ref{fig: SI_int R sweep_phi PSK}), which leads to a higher $V_\mathrm{MPP}$ and a slightly higher $J_\mathrm{MPP}$ than in the ion-free scan, i.e., an ionic gain.
From $S_\mathrm{int}=100$\,cm\,s$^{-1}$ on, the ion-free MPP lies in the loss region, where the ions of the stabilized scan screen $\Delta\phi_\mathrm{PSK}$ (inset of Fig.\,\ref{fig4_Sint sweep}b and S\ref{fig: SI_int R sweep_phi PSK}) to almost zero, so that more current is lost at the interfaces, whereas the frozen-ion and ion-free scans, with higher $\Delta\phi_\mathrm{PSK}$, are less sensitive (Fig.\,S\ref{fig: SI_int R sweep_phi PSK}).
Therefore, the stabilized device delivers its power at a higher voltage but at a much lower current, so that the stabilized PCE falls below the ion-free PCE and decays rapidly.
This ionic loss of the stabilized device becomes much larger than in the ion density sweep. 
Here, the screening is complete as well, but this current itself decreases with $S_\mathrm{int}$ (Fig.\,S\ref{fig: SI_int R sweep_jv}).
The frozen-ion scan keeps the reinforcement stored at $V_\mathrm{pre}$ at every $S_\mathrm{int}$, so that its PCE stays above the ion-free PCE (Fig.\,\ref{fig4_Sint sweep}a).

$J_\mathrm{sc}$ in Fig.\,\ref{fig4_Sint sweep}a again seems to contradict the displacement in Fig.\,\ref{fig4_Sint sweep}b. The ionic loss in $J_\mathrm{sc}$ grows strongly although the ions reach the same final state at short circuit.
In Fig.\,\ref{fig2_ion density sweep}f and Fig.\,\ref{fig3_dielectric constant sweep}d, the ion density and the TL capacitance move the stabilized state along the curve of $J_\mathrm{sc}$ versus $\Delta\phi_\mathrm{PSK}$. Here, the stabilized states stay at the same $\Delta\phi_\mathrm{PSK}$ (diamonds in Fig.\,\ref{fig4_Sint sweep}d), whereas $S_\mathrm{int}$ changes the curve itself.
With a large $\Delta\phi_\mathrm{PSK}$ at short circuit, as in the frozen-ion and ion-free states, the carriers are extracted before they recombine, and $J_\mathrm{sc}$ is barely changed by $S_\mathrm{int}$ (Fig.\,\ref{fig4_Sint sweep}a).
In the stabilized state, the ions have screened $\Delta\phi_\mathrm{PSK}$, and the higher $S_\mathrm{int}$ is, the more carriers recombine at the interfaces instead of being extracted.\cite{calado2016evidence,neukom2017perovskite}
Thus, the ionic loss in $J_\mathrm{sc}$ needs both conditions. The ions lower $\Delta\phi_\mathrm{PSK}$, and $S_\mathrm{int}$ determines how much current this costs.

This answers the second question. The ionic loss is amplified by electronic parameters, here the interface recombination, although the ionic state is unchanged. The ionic state determines how much $\Delta\phi_\mathrm{PSK}$ the ions leave across the perovskite, whereas the interface recombination determines how much current is lost at this $\Delta\phi_\mathrm{PSK}$. Thus, a variation of the interface recombination changes not only the PCE of the frozen-ion scan but also $\Delta$PCE and $\Delta J_\mathrm{sc}$, which could be mistaken for a change of the mobile ions when different interfaces, passivation layers or aging stages are compared.

\section{Conclusion}

In summary, this work provides a mechanistic understanding of the ionic loss measured by the difference in power conversion efficiency ($\Delta$PCE) and short-circuit current density ($\Delta J_\mathrm{sc}$) between fast and stabilized $J-V$ scans in perovskite solar cells.
By tracking the average ionic displacement and comparing both scans with an ion-free reference, we show that the two differences depend on the ionic state reached during the scan and on how the device responds to that state, rather than on the ions themselves.
During the stabilized scan, the ions screen the potential drop across the perovskite ($\Delta \phi_\mathrm{PSK}$), which causes a local gain above the ion-free voltage and a local loss below it.
The fast scan retains the reinforcing ionic distribution of the preconditioning, and the resulting efficiency gain also contributes to $\Delta$PCE.
At short circuit, this reinforcement adds negligible current when the ion-free scan already collects nearly all photogenerated carriers, so that $\Delta J_\mathrm{sc}$ directly measures the current lost to ionic screening.

To separate the ionic state from the response of the device, we vary the ion density and the transport-layer (TL) capacitance, which change the ionic state, and the interface recombination, which changes the response.
A higher ion density completes the screening with a smaller average ionic displacement and increases $\Delta J_\mathrm{sc}$, whereas $\Delta$PCE grows mainly through the gain of the fast scan.
A higher TL capacitance leaves a larger $\Delta \phi_\mathrm{PSK}$ although more ions redistribute, so that $\Delta J_\mathrm{sc}$ and $\Delta$PCE almost vanish.
In both cases, the ionic loss in $J_\mathrm{sc}$ follows the $\Delta \phi_\mathrm{PSK}$ that the ions leave across the perovskite, not their displacement.
A higher interface recombination makes $\Delta J_\mathrm{sc}$ grow strongly although the ionic state remains unchanged, and it turns the gain in stabilized PCE relative to the ion-free reference into a loss.
Consequently, a small $\Delta$PCE or $\Delta J_\mathrm{sc}$ does not mean few mobile ions, and a growing one during aging is no proof of more mobile ions without an independent measurement of the ion density.
Therefore, the TL capacitance and the interface recombination must be known before the ionic losses of different devices or aging stages are compared.
Our findings provide a framework for interpreting $\Delta$PCE and $\Delta J_\mathrm{sc}$, an essential step toward separating the role of the mobile ions from that of the device in the performance loss of perovskite solar cells.

\medskip
\textbf{Data availability} \par 
The data supporting this article have been included as part of the Supporting Information (SI) file. Raw data are available upon reasonable request to the corresponding author.

\medskip
\textbf{Ethics declarations} \par 
Ethics and Consent to Participate declarations: not applicable. \\
The authors declare no competing interests.

\medskip

\bibliographystyle{unsrt}
\bibliography{reference}

\clearpage
\begingroup
\RaggedRight
\setcounter{page}{1}
\setcounter{section}{0}
\setcounter{figure}{0}
\setcounter{table}{0}
\captionsetup[subfigure]{labelformat=empty}
\renewenvironment{affiliations}{%
  \par\medskip\large\setlength{\parindent}{0pt}%
}{\par}

\renewcommand{\figurename}{Figure S}
\renewcommand{\tablename}{Table S}


\title{\textbf{Supporting Information} to: \\ 
Linking Ionic Redistribution to Efficiency and Short-Circuit Current in Fast and Stabilized Current-Voltage Scans of Perovskite Solar Cells
}

\maketitle


\author{Shudi Jiao\textsuperscript{1},}
\author{Zhaosheng Xia\textsuperscript{2},}
\author{Xingang Ren\textsuperscript{2},}
and \author{Wei E.I. Sha\textsuperscript{1,*}}

\begin{affiliations}
\normalsize
\textsuperscript{1}College of Information Science and Electronic Engineering, Zhejiang University, Hangzhou 310058, China\\
\textsuperscript{2}State Key Laboratory of Opto-Electronic Information Acquisition and Protection Technology, Anhui University, Hefei, 230601, China\\
\textsuperscript{*}Corresponding authors: Wei E.I. Sha (weisha@zju.edu.cn).

\end{affiliations}




\clearpage

\section{Simulation parameters}

\begin{table}[htbp]
    \centering
    \renewcommand\arraystretch{1.4}
    \setlength{\tabcolsep}{8pt}
    \caption{Baseline parameter set for the symmetric confined model.}
    \begin{tabular}{ccccccccc}
    \toprule
      & anode &  HTL  & interface &   perovskite  & interface &   ETL & cathode \\
         \midrule
        Thickness (nm) & &   30 & &  500 & & 30 & \\ 
         Conduction band (eV) & &  2.4 & & 3.9 & & 4 & \\ 
         Valence band (eV) & &  5.4 & &  5.5 & &   7 & \\ 
         Work function (eV) & 5.3 & & & & & & 4.1 \\
        Dielectric constant  & & 3 & &  22 & &  3 & \\ 
         CB effective density of states ($\text{cm}^{-3}$) & &  $10^{20}$ & &   $2.2\times10^{18}$  & &  $10^{20}$ & \\
         VB effective density of states ($\text{cm}^{-3}$) & &  $10^{20}$  & &   $2.2\times10^{18}$  & &   $10^{20}$ & \\ 
         Electron mobility ($\text{cm}^2\text{V}^{-1}\text{s}^{-1}$) & &  $10^{-4}$  & &   1  & &   $10^{-4}$ & \\ 
         Hole mobility ($\text{cm}^2\text{V}^{-1}\text{s}^{-1}$) & &  $10^{-4}$ & &   1  & &   $10^{-4}$ & \\ 
         \makecell[c]{Bimolecular recombination coefficient \\ (cm$^{3}$\,s$^{-1}$)} & &    & &   $10^{-11}$  & &   & \\ 
         SRH electron lifetime (\text{ns}) & &  -  & &   500  & &   - & \\ 
         SRH hole lifetime (\text{ns}) & &  -  & &   500  & &   - & \\ 
         \makecell[c]{Interface recombination velocity\\(cm$\,$s$^{-1}$)} & &  & 100 & & 100 & & \\ 
         Anion density (cm$^{-3}$) & &   & &   $10^{17}$  & &   & \\ 
         Cation density (cm$^{-3}$) & &   & &   $10^{17}$  & &   & \\ 
         Anion mobility ($\text{cm}^2\text{V}^{-1}\text{s}^{-1}$) & &   & &   $4\times10^{-8}$  & &   & \\ 
         Cation mobility ($\text{cm}^2\text{V}^{-1}\text{s}^{-1}$) & &   & &   $4\times10^{-8}$  & &   & \\ 
        \bottomrule
    \end{tabular}
    \label{tab: SI_simulation parameters 1}
\end{table}

\clearpage

\section{Supplementary figures}

\begin{figure}[htbp]
\centering
  \includegraphics[width=\linewidth]{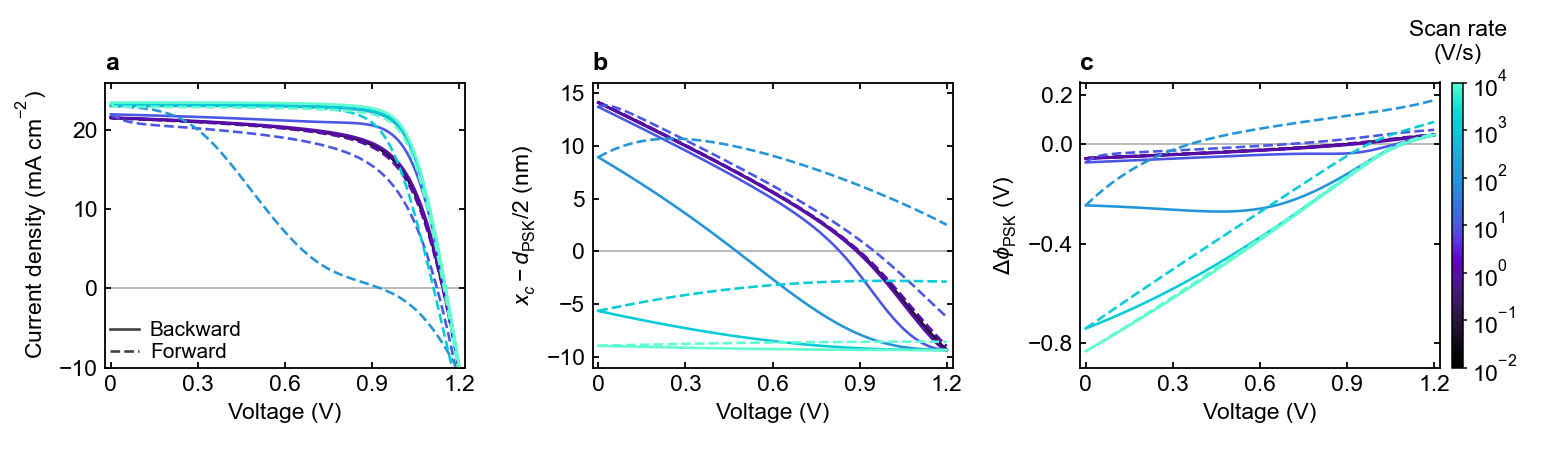}
  \caption{Effect of the scan rate on the baseline device (parameters in Table\,S\ref{tab: SI_simulation parameters 1}). (a) $J$--$V$ curves at scan rates from $10^{-2}$ to $10^4$\,V\,s$^{-1}$. The device is stabilized at 1.2\,V and then scanned backward to 0\,V (solid lines) and forward to 1.2\,V (dashed lines). (b) Average cation displacement, $\Delta\bar{x}_c=\bar{x}_c-d_\mathrm{PSK}/2$, and (c) potential drop across the perovskite, $\Delta\phi_\mathrm{PSK}$, along the same scans. }
  \label{fig: SI_figure_scan rate and ion density}
\end{figure}

\begin{figure}[htbp]
\centering
  \includegraphics[width=0.75\linewidth]{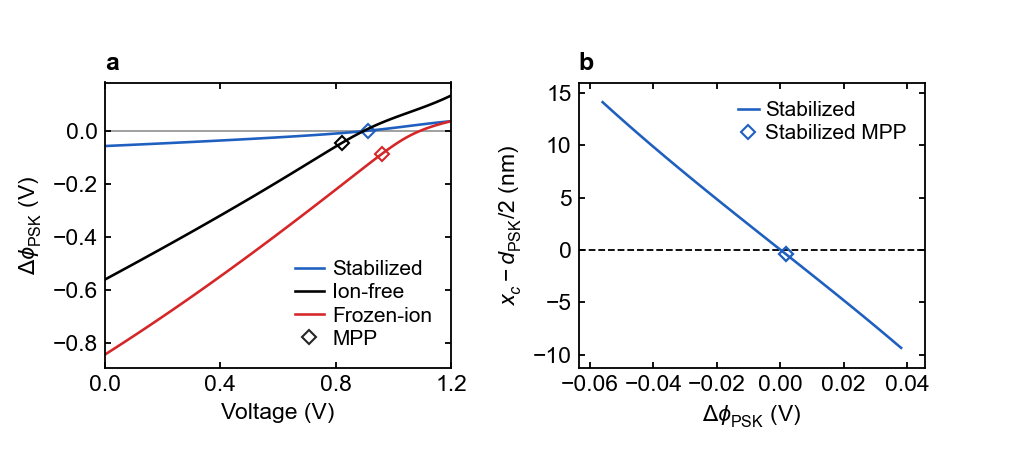}
  \caption{Potential drop across the perovskite, $\Delta\phi_\mathrm{PSK}$, of the baseline device (parameters in Table\,S\ref{tab: SI_simulation parameters 1}). (a) $\Delta\phi_\mathrm{PSK}$ versus voltage in the frozen-ion ($V_\mathrm{pre}=V_\mathrm{bi}$), ion-free ($V_\mathrm{pre}=V_\mathrm{if}$) and stabilized (0.01\,V\,s$^{-1}$) scans. The diamonds mark the MPPs. (b) Average cation displacement, $\Delta\bar{x}_c=\bar{x}_c-d_\mathrm{PSK}/2$, versus $\Delta\phi_\mathrm{PSK}$ along the stabilized scan. The diamond marks the MPP, and the dashed line marks the ion-free state.}
  \label{fig: SI_phi_PSK_frozen ion}
\end{figure}

\begin{figure}[htbp]
\centering
  \includegraphics[width=0.5\linewidth]{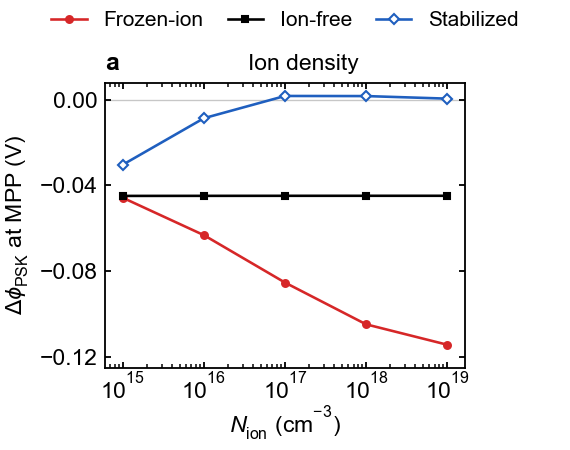}
  \caption{Potential drop across the perovskite at the MPP, $\Delta\phi_\mathrm{PSK}$, of the frozen-ion ($V_\mathrm{pre}=V_\mathrm{bi}$), ion-free ($V_\mathrm{pre}=V_\mathrm{if}$) and stabilized (0.01\,V\,s$^{-1}$) scans versus the ion density $N_\mathrm{ion}$ (other parameters as in Table\,S\ref{tab: SI_simulation parameters 1}).}
  \label{fig: SI_ion density sweep_phi PSK at MPP}
\end{figure}

\begin{figure}[htbp]
\centering
  \includegraphics[width=\linewidth]{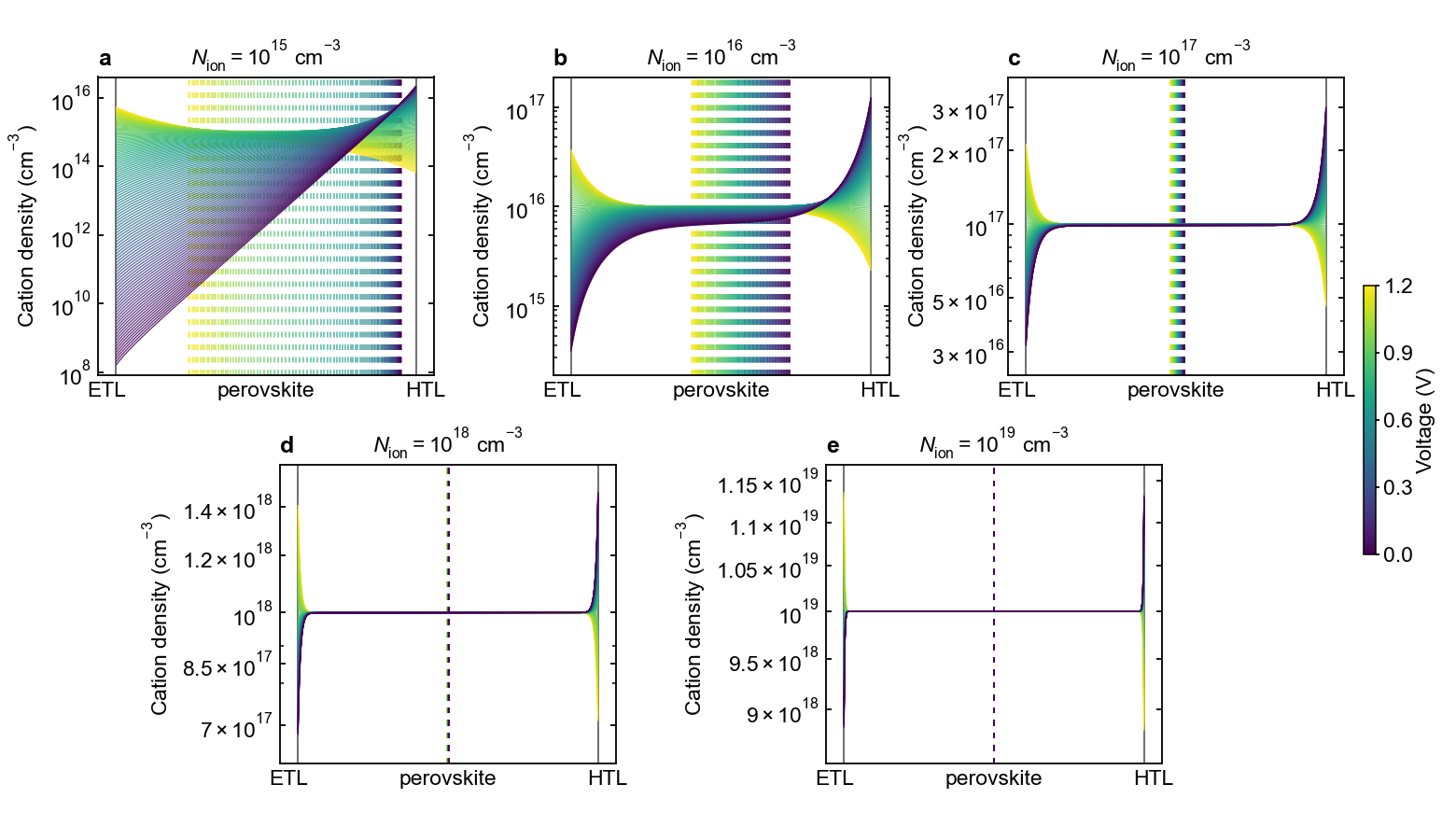}
  \caption{Cation density profiles across the perovskite along the stabilized scan for $N_\mathrm{ion}$ of (a) $10^{15}$, (b) $10^{16}$, (c) $10^{17}$, (d) $10^{18}$ and (e) $10^{19}$\,cm$^{-3}$ (other parameters as in Table\,S\ref{tab: SI_simulation parameters 1}). The dashed vertical lines mark the cation centroid, $\bar{x}_c$, at each voltage. }
  \label{fig: SI_ion density sweep_ion distribution}
\end{figure}

\begin{figure}[htbp]
\centering
  \includegraphics[width=0.75\linewidth]{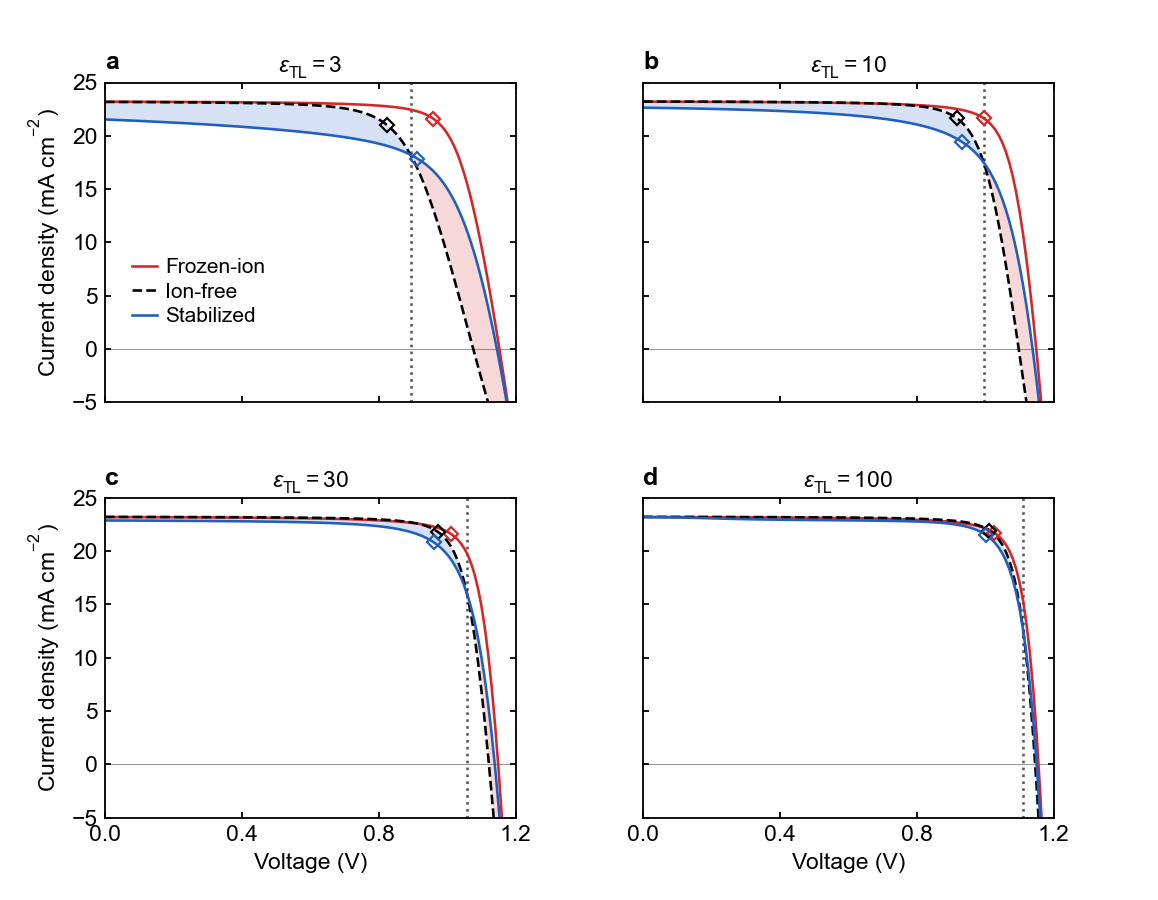}
  \caption{$J-V$ curves of the frozen-ion ($V_\mathrm{pre}=V_\mathrm{bi}$), ion-free ($V_\mathrm{pre}=V_\mathrm{if}$) and stabilized (0.01\,V\,s$^{-1}$) scans for $\epsilon_\mathrm{TL}$ of (a) 3, (b) 10, (c) 30 and (d) 100 (other parameters as in Table\,S\ref{tab: SI_simulation parameters 1}). The shaded areas mark the local loss (blue, $V<V_\mathrm{if}$) and the local gain (red, $V>V_\mathrm{if}$) of the stabilized scan relative to the ion-free curve, and the diamonds mark the MPPs.}
  \label{fig: SI_TL dielectric constant sweep_jv}
\end{figure}

\begin{figure}[htbp]
\centering
  \includegraphics[width=0.75\linewidth]{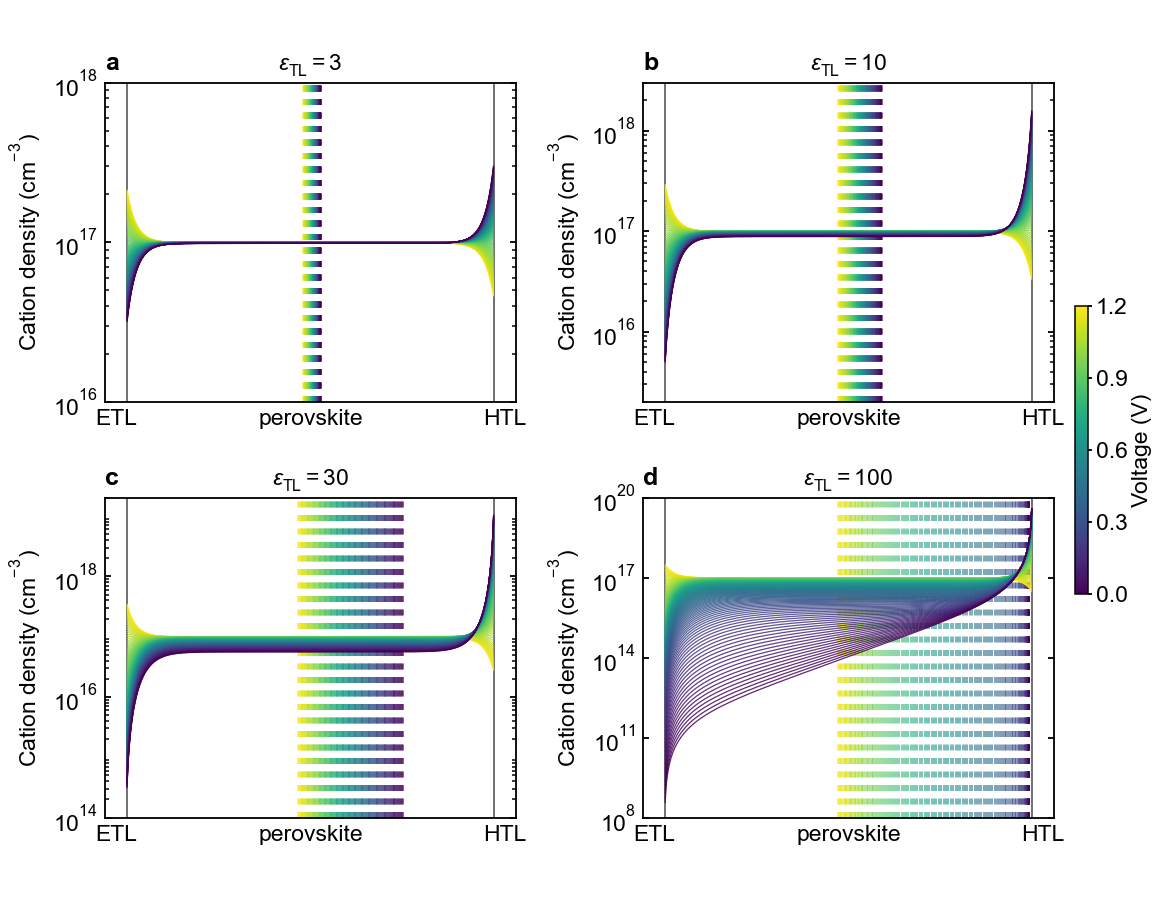}
  \caption{Cation density profiles across the perovskite along the stabilized scan for $\epsilon_\mathrm{TL}$ of (a) 3, (b) 10, (c) 30 and (d) 100 (other parameters as in Table\,S\ref{tab: SI_simulation parameters 1}). The dashed vertical lines mark the cation centroid, $\bar{x}_c$, at each voltage.}
  \label{fig: SI TL dielectric constant sweep_ion distribution.png}
\end{figure}

\begin{figure}[htbp]
\centering
  \includegraphics[width=0.75\linewidth]{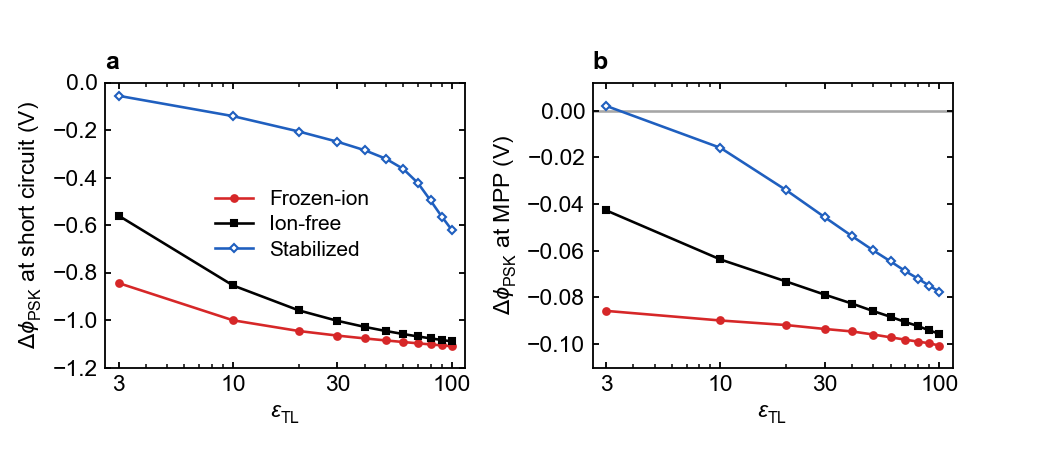}
  \caption{Potential drop across the perovskite, $\Delta\phi_\mathrm{PSK}$, of the frozen-ion ($V_\mathrm{pre}=V_\mathrm{bi}$), ion-free ($V_\mathrm{pre}=V_\mathrm{if}$) and stabilized (0.01\,V\,s$^{-1}$) scans versus the TL dielectric constant. (a) $\Delta\phi_\mathrm{PSK}$ at short circuit. (b) $\Delta\phi_\mathrm{PSK}$ at the MPP. The solid line in grey marks $\Delta\phi_\mathrm{PSK}=0$.}
  \label{fig: SI_TL dielectric constant sweep_phi PSK}
\end{figure}

\begin{figure}[htbp]
\centering
  \includegraphics[width=0.75\linewidth]{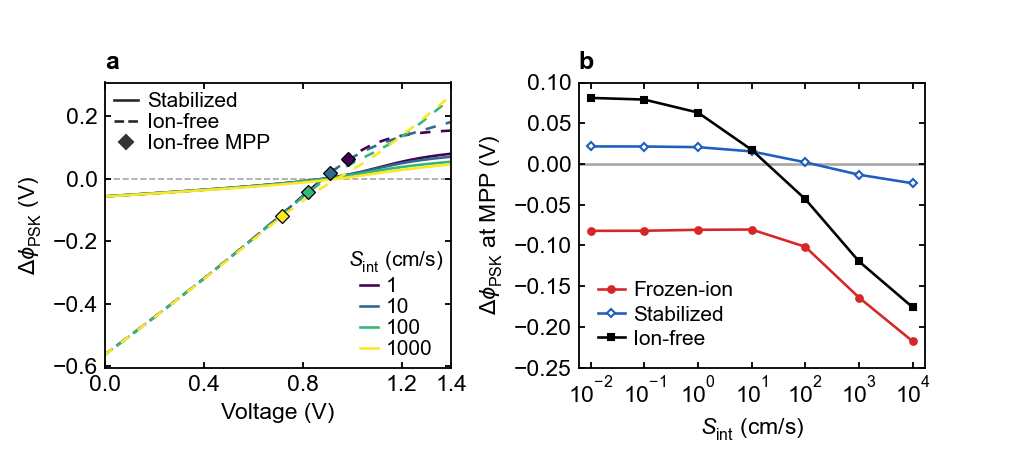}
  \caption{Potential drop across the perovskite, $\Delta\phi_\mathrm{PSK}$, in the interface recombination velocity sweep (other parameters as in Table\,S\ref{tab: SI_simulation parameters 1}). (a) $\Delta\phi_\mathrm{PSK}$ versus voltage along the stabilized scan (0.01\,V\,s$^{-1}$, solid lines) and in the ion-free scan ($V_\mathrm{pre}=V_\mathrm{if}$, dashed lines) for $S_\mathrm{int}$ of 1, 10, 100 and 1000\,cm\,s$^{-1}$. The diamonds mark the MPPs of the ion-free scans. (b) $\Delta\phi_\mathrm{PSK}$ at the MPP of the frozen-ion ($V_\mathrm{pre}=1.4$\,V), ion-free and stabilized scans versus $S_\mathrm{int}$.}
  \label{fig: SI_int R sweep_phi PSK}
\end{figure}

\begin{figure}[htbp]
\centering
  \includegraphics[width=\linewidth]{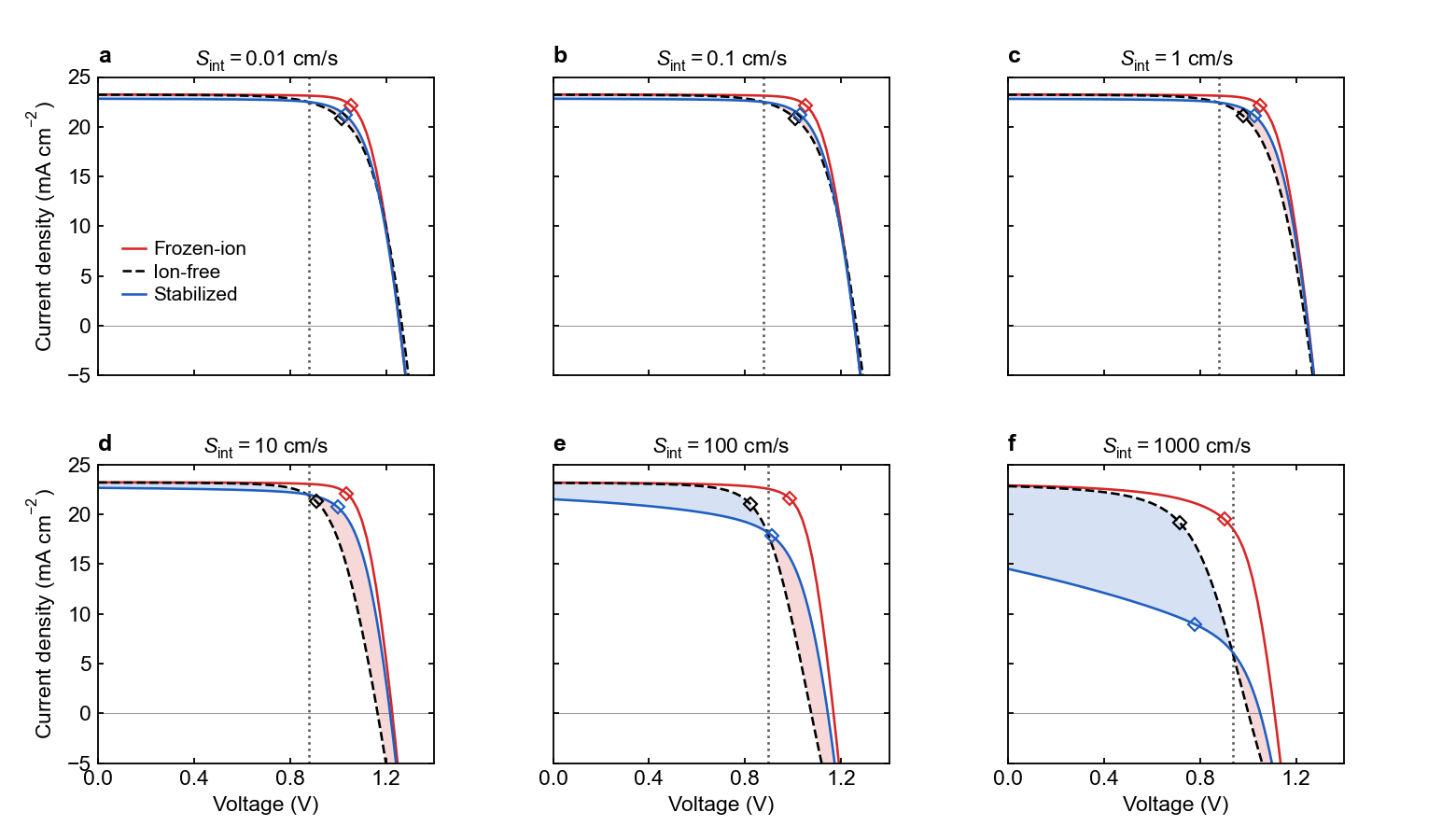}
  \caption{$J-V$ curves of the frozen-ion ($V_\mathrm{pre}=1.4$\,V), ion-free ($V_\mathrm{pre}=V_\mathrm{if}$) and stabilized (0.01\,V\,s$^{-1}$) scans for $S_\mathrm{int}$ of (a) 0.01, (b) 0.1, (c) 1, (d) 10, (e) 100 and (f) 1000\,cm\,s$^{-1}$ at both perovskite/TL interfaces (other parameters as in Table\,S\ref{tab: SI_simulation parameters 1}). The shaded areas mark the local loss (blue, $V<V_\mathrm{if}$) and the local gain (red, $V>V_\mathrm{if}$) of the stabilized scan relative to the ion-free curve, and the diamonds mark the MPPs.}
  \label{fig: SI_int R sweep_jv}
\end{figure}

\newpage

\medskip


\clearpage
\endgroup

\end{document}